# Near-Infrared Combination Bands of Cosmic Fullerenes: $C_{60}/C_{70}$ Contributions in Tc 1 and Implications for Other Sources

Jianzhi Xu, Jiaqi Xin, and Gao-Lei Hou*

## Abstract

Recent JWST/NIRSpec observations of Tc 1 have revealed near-infrared (3.3–5.2 μm) emission features attributed to $C_{60}$ anharmonic combination bands, raising questions about their vibrational cooling mechanisms and possible contributions from $C_{70}$ counterparts. Here, we construct species-resolved anharmonic cooling spectra of $C_{60}$ and $C_{70}$ using calibrated anharmonic transition datasets including fundamentals, overtones, and combination bands. The resulting single-photon cooling spectra are weighted by the Tc 1 radiation field and compared with both the JWST/NIRSpec observations at 3.3–5.2 μm and the Spitzer/IRS observations at 5–22 μm. Both $C_{60}$ and $C_{70}$ show structured combination-band features, and their overlapping contributions improve the description of the observational near-infrared spectrum. Quantitative fitting favors a mixed $C_{60}/C_{70}$ model over a $C_{60}$-only model, with $C_{70}$ accounting for approximately 37.7% of the modeled frequency-integrated fullerene emission over 3.3–5.2 μm (95% bootstrap interval: 14.1–53.6%), although this fraction may not directly represent its molecular abundance. Weak and unassigned residual features in the AKARI/IRC spectrum of M 4-18 tentatively suggest fullerene combination bands but require further confirmation with the high-resolution data from JWST/NIRSpec. These results provide important predictions for interpreting near-infrared fullerene emission in Tc 1 and motivate further searches for related combination-band features in other fullerene-containing sources.

Corresponding author: gaolei.hou@xjtu.edu.cn

MOE Key Laboratory for Non-Equilibrium Synthesis and Modulation of Condensed Matter, School of Physics, Xi'an Jiaotong University, Xi'an, 710049 P. R. China

# 1. Introduction

Fullerenes are among the few molecules that were identified in space through species-specific infrared fingerprints (B. A. McGuire 2022). The first astronomical detection of neutral $C_{60}$ and $C_{70}$ was made in the planetary nebula Tc 1, based on the four infrared-active $C_{60}$ fundamental bands at 7.0, 8.5, 17.4, and 18.9 μm and a set of weaker $C_{70}$ mid-infrared bands (J. Cami et al. 2010). Subsequent detection in reflection nebulae, Galactic and Magellanic Cloud planetary nebulae, proto-planetary nebulae, R Coronae Borealis stars, post-AGB environments, and photodissociation regions established fullerenes as robust products of cosmic carbon processing (D. A. García-Hernández et al. 2010; K. Sellgren et al. 2010; D. A. García-Hernández et al. 2011a; D. A. García-Hernández et al. 2011b; C. Gielen et al. 2011; Y. Zhang & S. Kwok 2011; J. Bernard-Salas et al. 2012; D. A. García-Hernández et al. 2012; E. Peeters et al. 2012; P. Castellanos et al. 2014; M. Otsuka et al. 2014; O. Berné et al. 2017). In parallel, the identification of five near-infrared diffuse interstellar bands (DIBs) associated with electronic absorption by $C_{60}^{+}$ marked a major advance in the astronomical identification of fullerene-related species (E. K. Campbell et al. 2015; M. Cordiner et al. 2019). For neutral $C_{60}$ and $C_{70}$, however, astronomical studies have relied almost exclusively on their mid-infrared fundamental vibrational bands.

Recently, James Webb Space Telescope (JWST) opened a new spectral window for this problem. NIRSpec observations of Tc 1 detected broad emission features between 3.3 and 5.2 μm (M. M. Giese et al. 2026), spatially coincident with the fullerene ring (J. Cami et al. 2018). These broad emission features were assigned to $C_{60}$ anharmonic combination bands (M. M. Giese et al. 2026). However, the contributions of non-fundamental transitions to vibrational cooling and the possible contribution of $C_{70}$ to the observed emission remain unresolved. Although Giese et al. discussed a possible contribution from $C_{70}$, species-resolved anharmonic spectral predictions and vibrational cooling calculations for $C_{70}$ were not explored (M. M. Giese et al. 2026).

This issue is particularly important because Tc 1 contains both $C_{60}$ and $C_{70}$ without much contamination from other species, like polycyclic aromatic hydrocarbons (PAHs; J. Cami et al. 2010). $C_{70}$ has lower symmetry and a denser vibrational manifold than $C_{60}$, and its overtone and combination bands may also contribute to the same 3.3–5.2 μm region. Yet no species-resolved cooling model has tested whether the near-infrared fullerene emissions in Tc 1 are a pure $C_{60}$ signal or a mixed $C_{60}/C_{70}$ anharmonic cooling signature. This knowledge gap also affects the interpretation of other fullerene-containing planetary nebulae, where fullerene bands can coexist with PAH emission, H I lines, and $H_2$ lines (C.-H. Hsia et al. 2026).

Here, we interpreted the fullerene near-infrared emission spectrum through species-resolved anharmonic calculations and single-photon vibrational cooling simulations of neutral $C_{60}$ and $C_{70}$. To our knowledge, this provides the first detailed theoretical predictions of $C_{70}$ combination-band transitions in the 3.3–5.2 μm region. The resulting cooling spectra allow us to examine the excitation-energy dependence of near-infrared emission and quantify non-fundamental contributions within the mid-infrared fullerene bands, particularly near 7.0 and 8.5 μm. We compared the predicted $C_{60}$ and $C_{70}$ spectra with the published JWST/NIRSpec and Spitzer/IRS observations of Tc 1, and further quantitatively compared $C_{60}$-only, an equal-integrated-emission 1:1 $C_{60}/C_{70}$, and free-ratio mixed models against the JWST/NIRSpec spectrum to assess the effect of including $C_{70}$ and estimate its contribution to the total frequency-integrated emissions. Finally, we examined the archival AKARI/IRC spectrum of M 4-18 for tentative signatures in the predicted near-infrared windows and propose observational tests using coordinated JWST/NIRSpec and MIRI-MRS spectroscopy of fullerene-containing sources beyond Tc 1.

# 2. Methods

Geometry optimizations and anharmonic frequency calculations based on second-order vibrational perturbation theory (VPT2; V. Barone 2005; V. Barone et al. 2014) for $C_{60}$ and $C_{70}$ were performed at the BP86/6-31G(d) level (W. J. Hehre et al. 1972; P. C. Hariharan & J. A. Pople 1973; A. D. Becke 1988; J. P. Perdew

& Y. Wang 1992) using Gaussian 09 (M. J. Frisch et al. 2013). Our previous work benchmarked harmonic frequencies of fullerene-related species and demonstrated good overall agreement between the BP86 anharmonic spectrum of $C_{60}^{+}$ and experiment (J. Z. Xu et al. 2023). In the present work, we also benchmarked BP86/6-31G(d) and B3LYP/6-31G(d) anharmonic calculations for neutral $C_{60}$ and $C_{70}$, as shown in Table A1 and Figure A1 in the Appendix A. For the four experimentally measured infrared-active $C_{60}$ fundamental band centers, BP86 systematically underestimates the experimental values, whereas B3LYP exhibits errors of alternating signs. Although B3LYP yields a smaller uncalibrated mean absolute error, the systematic frequency bias of BP86 provides a more consistent basis for empirical frequency calibration. The polarized 6-31G(d) basis set was used because polarization functions were shown to be essential for describing the structure, dipole-derivative changes, and anharmonic intensity redistribution in fullerene overtone and combination bands (J. Z. Xu & G.-L. Hou 2022), whereas the recent assignments of $C_{60}$ near-infrared combination bands were based on B3LYP/6-31G calculations without polarization functions (M. M. Giese et al. 2026). Despite differences in functionals, basis sets, and frequency calibration procedures, our BP86/6-31G(d) spectrum shows broadly qualitative agreement with the B3LYP/6-31G spectrum reported by Giese et al. (2026), with similar distributions of prominent combination-band features but noticeable differences in individual peak positions and relative intensities (Figure A2). Notably, whereas Giese et al. empirically aligned their calculated anharmonic spectrum with the observational near-infrared features, our primary frequency calibration was derived from experimental $C_{60}$ fundamental bands. An additional two-interval alignment to the Tc 1 spectrum yields overall agreement in peak positions and spectral profiles across 3.3–5.2 μm (Figure B1).

A method-dependent frequency calibration was derived from the four observational $C_{60}$ fundamental bands at 527, 576, 1182, and 1429 $cm^{-1}$. For BP86, a linear regression of the experimental band centers against the calculated band centers yielded the calibration equation $\nu_{corr} = 1.007\nu_{calc} + 8.49$, with an in-sample root-mean-square error of approximately 4.58 $cm^{-1}$. This correction was applied consistently to the calculated transition wavenumbers of $C_{60}$ and $C_{70}$, including their fundamental, overtone, and combination-band transitions. Because the 3.3–5.2 μm region lies outside the four fundamental calibration points, this application is an empirical extrapolation rather than an independently validated correction scheme. Harmonic infrared intensities were used for fundamental bands, whereas anharmonic intensities were retained for overtone and combination-band transitions. This hybrid treatment avoids numerical instabilities encountered in certain calculated anharmonic fundamental intensities (H. Salzmann et al. 2024; E. Katz et al. 2026; A. B. McCoy 2026), while allowing non-fundamental transitions absent from the harmonic approximation to be included. However, it is not fully self-consistent and may not capture all intensity redistribution associated with anharmonic resonances (C. J. Mackie et al. 2018; G. Mulas et al. 2018). The integrated infrared intensities were converted to Einstein spontaneous-emission coefficients (A. Pathak & S. Rastogi 2008; F. Puletti et al. 2010) using

$$A_i = 1.2512 \times 10^{-7} \tilde{\nu}_i{}^2 I_i,$$

with $A_i$ in $s^{-1}$, $\tilde{\nu}_i$ in $cm^{-1}$, and $I_i$ in km/mol.

The infrared cooling cascade was modeled after absorption of a single stellar photon, following the stochastic-heating framework commonly used for small carbonaceous grains and PAHs (B. Draine & A. Li 2001; C. J. Mackie et al. 2018). At a given internal energy $E$, an effective vibrational temperature $T(E)$ was obtained by inverting the harmonic vibrational internal-energy function, excluding zero-point energy. The emission rate of transition $i$ was then calculated as

$$R_i(E) = A_i f_i[T(E)],$$

where $f_i$ is the upper-state population factor. Fundamental transitions were treated with Bose-Einstein occupation factors, whereas overtones and combination bands were treated with Boltzmann activation factors. During the cooling cascades, the effective vibrational temperatures range approximately from 120 to 1450 K for $C_{60}$ and from 110 to 1300 K for $C_{70}$. In the 3.3–5.2 μm region, transitions involving component modes below 450 $cm^{-1}$ account for only 0.32% and 0.41% of the summed raw combination-band intensities of $C_{60}$ and $C_{70}$, respectively. Nevertheless, the Boltzmann treatment does not explicitly account for the populations of individual component modes, introducing additional uncertainty at elevated temperatures. The instantaneous power was

$$P_i(E) = R_i(E)h\tilde{\nu}_i,$$

and each cooling step was distributed according to $P_i(E)/\sum_j P_j(E)$. Summing over the full cascade gives the emitted energy carried by each transition.

The discrete emitted-line spectra were broadened with Lorentzian profiles using a full width at half maximum of 20 $cm^{-1}$. This empirical broadening was adopted to facilitate comparison with the JWST observations and to visualize overlapping transitions; it is not intended to represent intrinsic molecular linewidths. The same broadening width was used by Giese et al. for their theoretical $C_{60}$ combination-band spectrum (M. M. Giese et al. 2026). Band-integrated cooling fractions were obtained by summing the emitted energies within the 3.3–5.2 μm near-infrared region, the 6.3–6.7 μm region, and the mid-infrared fullerene fundamental-band windows.

The JWST/NIRSpec spectrum of Tc 1 was extracted from the Level-3 NIRSpec/IFU G395H/F290LP data cube retrieved from MAST. The wavelength and uncertainty arrays were read from the calibrated cube, and channels flagged by the data-quality mask were excluded. The extracted spectrum retains the astronomical continuum; no additional smoothing or continuum subtraction was applied to the displayed data. The Spitzer/IRS data were retrieved from the archival Level-1 products for AORKEY 11321600. Repeated observations were combined using inverse-variance weighting after excluding flagged samples. The SL and SH spectra were scaled relative to LH using continuum regions in the overlapping wavelength ranges, and the spectral orders were subsequently stitched together. The archival spectrum initially retains the astronomical continuum.

To simulate the Tc 1 fullerene ring, the single-photon cooling spectra were weighted by the stellar photon absorption rate,

$$\frac{d\Gamma}{dE} = \frac{F_E(E,r)\sigma_{\text{abs}}(E)}{E}$$

where $F_E(E,r)$ is the stellar energy flux at the molecular location and $\sigma_{\text{abs}}(E)$ is the absorption cross section of the fullerene species. The central star was approximated as a diluted blackbody with $T_{eff} = 34060 \text{ K}$ and $L_* = 3480\ L_\odot$ (M. Otsuka et al. 2014; M. M. Giese et al. 2026). The emitting fullerene ring was placed at an angular radius of 5.5″ from the central star, consistent with the observed 5–6″ $C_{60}/C_{70}$ emission ring, and a distance of 3530 pc was adopted, corresponding to a physical radius of 0.094 pc (N. Chornay & N. Walton 2021).

For $C_{60}$, the fiducial absorption weighting used the experimentally constrained gas-phase absolute photoabsorption cross section (J. Berkowitz 1999). For $C_{70}$, the same radiation-field weighting procedure was applied using the absolute photoabsorption cross section of $C_{70}$ thin films measured from the visible to vacuum-ultraviolet region (H. Yagi et al. 2009), because no gas-phase $C_{70}$ dataset covers the full photon-energy range required for the present stellar-radiation weighting. The resulting radiation-field-weighted $C_{60}$ and $C_{70}$ spectra were used for comparison with the JWST/NIRSpec spectrum and the Spitzer/IRS spectrum of Tc 1.

To assess the limitations of the blackbody approximation, we additionally adopted a pure-hydrogen stellar-atmosphere spectrum calculated using the Tübingen non-local thermodynamic equilibrium (NLTE) Model-Atmosphere Package (TMAP; T. Rauch et al. 2018; M. Gómez-Muñoz et al. 2024), with an effective temperature of 30,000 K and a surface gravity of log $g$ = 4.0. To further examine the effects of atmospheric metallicity and metal-line blanketing, we also adopted a solar-metallicity ($Z/Z_{\odot} = 1$) NLTE stellar-atmosphere spectrum from the TLUSTY OSTAR2002 grid, using the same effective temperature and surface gravity (T. Lanz & I. Hubeny 2003). For a direct comparison, the OSTAR2002 and pure-hydrogen TMAP spectra were both considered without internal extinction ($A_V = 0$), and the photon absorption rates were integrated over each 0.1 eV energy bin before weighting the corresponding single-photon cooling spectra. All other model parameters, including the stellar luminosity, fullerene-ring geometry, absorption cross sections, and molecular cooling spectra, were kept unchanged. We also applied illustrative internal extinction of $A_V = 0.1–0.3$ mag using the Cardelli–Clayton–Mathis extinction law (J. A. Cardelli et al. 1989). These calculations were used to assess the sensitivity of the results to the radiation-field shape and internal extinction.

The JWST/NIRSpec spectrum of Tc 1 was fitted using $C_{60}$ and $C_{70}$ templates normalized to unit frequency-integrated emission over 3.3–5.2 μm. Given the overall agreement between the theoretical relative peak-intensity patterns and the observed spectral features, the peak positions obtained from original anharmonic frequency calculations were calibrated separately over two spectral intervals (1920–2385 and 2450–3120 $cm^{-1}$), using the JWST/NIRSpec spectrum of Tc 1 as the observational reference. The corresponding frequency shifts were +51.9 to +83.9 $cm^{-1}$ and +19.1 to +21.5 $cm^{-1}$, respectively. Three models were compared: $C_{60}$ alone, an equal integrated-emission (1:1) $C_{60}/C_{70}$ mixture, and a mixed model with independently varying ratios. Model performance was evaluated using the root-mean-square error (RMSE), uncertainty-weighted chi-squared statistic, Akaike information criterion (AIC), and Bayesian information criterion (BIC). The significance of the improvement of the free-ratio model over the $C_{60}$-only model was assessed using a moving-block bootstrap with weighted least-squares (WLS) fitting.

## 3. Results and discussion

### 3.1. Near-infrared combination bands: vibrational origins and cooling energetics

The JWST/NIRSpec spectrum of Tc 1 demonstrates that fullerene emission is not limited to the four mid-infrared $C_{60}$ fundamentals. Using the anharmonic transition datasets and single-photon cooling model described in Section 2, we examined the energy-dependent near-infrared emission characteristics of $C_{60}$ and $C_{70}$. As shown in Figure 1, both species produce weak, overlapping combination-band features in the 3.3–3.9 μm region. The 4.3–5.2 μm region provides a more distinct comparison, where both species exhibit pronounced emission features whose positions qualitatively correspond to several observed peaks, although their detailed intensity patterns differ. These results suggest that $C_{60}$ provides much of the prominent peak structure, while $C_{70}$ may contribute additional blended features associated with its lower symmetry and richer vibrational spectrum.

The 3.3–5.2 μm emission is produced by a large number of weak but collectively important anharmonic transitions. In the calibrated $C_{60}$ library, 3331 non-zero-intensity transitions occur in this region, all of which are combination bands. Pure overtone transitions of centrosymmetric $C_{60}$ are electric-dipole forbidden. All 66 overtone entries in the 3.3–5.2 μm $C_{60}$ inventory have zero calculated infrared intensity and therefore contribute no emission; they are retained only for dataset completeness. The strongest $C_{60}$ features are dominated by combinations between high-frequency cage modes near 6.5–7.1 μm and lower-frequency cage modes at 13.6 μm. For example, the strongest $C_{60}$ transition in this region is at 4.42 μm, corresponding to a combination of modes near 6.5 and 13.6 μm. Other intense contributors also lie in the 4.3–4.7 μm region (Table 1). In the 3.3–3.9 μm region, the transitions mainly involve pairs of high-frequency cage modes at 6.5–7.1 and 7.6–8.1 μm, and their calculated emissions are relatively weak. The 3.9–4.3 μm region is dominated by combinations of modes at 7.7–7.8 and 9.2–9.3 μm. In the 4.7–5.2 μm region, the main contributions arise from combinations of modes at 7.6–7.7 and 13.5–13.6 μm. The resulting spectral features reflect the distribution of combination transitions and their calculated emission strengths during the cooling cascade.

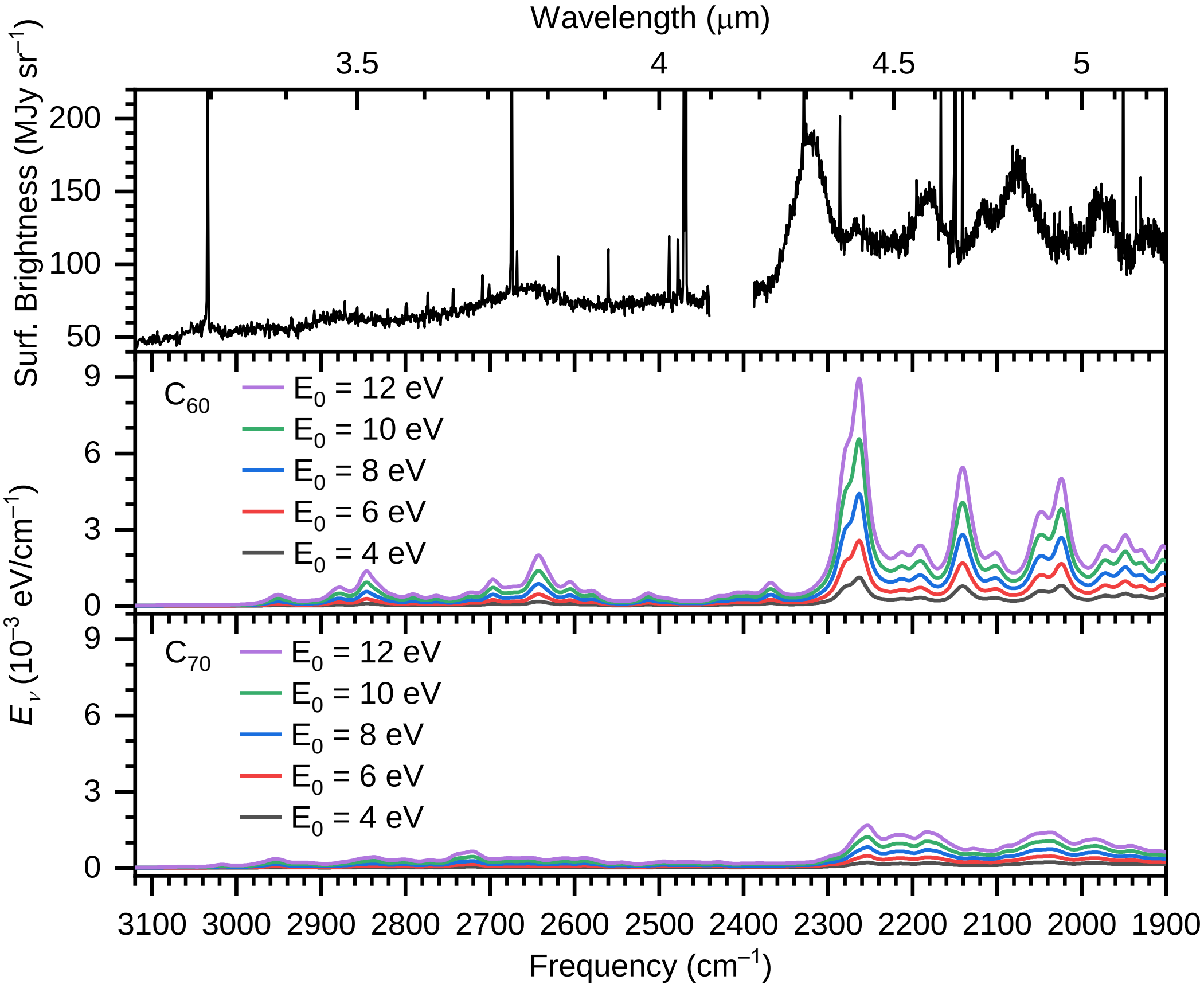

**Figure 1.** Energy-dependent near-infrared anharmonic cooling spectra of $C_{60}$ and $C_{70}$ compared with the JWST/NIRSpec 3.3–5.2 μm fullerene-ring spectrum of Tc 1 (M. M. Giese et al. 2026). The calculated $C_{60}$ and $C_{70}$ spectra are shown on the same emitted-energy density scale, representing the energy emitted per photon absorption event without independent normalization or abundance weighting.

**Table 1.** Representative anharmonic transitions contributing to the 3.3–5.2 μm emission of $C_{60}$ and $C_{70}$. The complete $C_{60}$ and $C_{70}$ transition inventories are available as a dataset (J. Z. Xu et al. 2026).

| Species | Region/μm | Number of non-zero-intensity transitions | Representative modes-symmetry pairs | Mode character | Strongest intensity/km mol$^{-1}$ |
| --- | --- | --- | --- | --- | --- |
| $C_{60}$ | 3.3–3.9 | 858 | $\mathrm{G_u} \otimes \mathrm{H_g}$<br>$H_{\mathrm{u}} \otimes T_{2g}$ | 6.5–7.1 μm + 7.6–8.1 μm modes | 0.201 |
| $C_{60}$ | 3.9–4.3 | 491 | $G_u \otimes G_g$ | 7.7–7.8 μm + 9.2–9.3 μm modes | 0.059 |
| $C_{60}$ | 4.3–4.7 | 765 | $\mathrm{G_u} \otimes T_{2g}$<br>$H_{\mathrm{u}} \otimes T_{2g}$ | 6.5–7.1 μm + 13.6 μm modes | 1.090 |
| $C_{60}$ | 4.7–5.2 | 1217 | $\mathrm{G_u} \otimes T_{2g}$ | 7.6–7.7 μm + 13.5–13.6 μm modes | 0.245 |
| $C_{70}$ | 3.3–3.9 | 1959 | $\mathrm{A}_1'' \otimes \mathrm{A}_2''$<br>$\mathrm{E}_1' \otimes \mathrm{E}_1''$<br>$\mathrm{E}_1'' \otimes \mathrm{A}_2''$<br>$E_1' \otimes A_2'$ | 6.5–7.1 μm + 7.4–8.3 μm modes | 0.352 |
| $C_{70}$ | 3.9–4.3 | 1115 | $\mathrm{A}_1'' \otimes \mathrm{A}_2'$<br>$\mathrm{E}_1' \otimes \mathrm{A}_1'$<br>$\mathrm{A}_1' \otimes \mathrm{A}_2''/\mathrm{E}_1''$<br>$E_1' \otimes A_2'$ | 7.6–8.1 μm + 8.1–8.3 μm modes | 0.074 |
| $C_{70}$ | 4.3–4.7 | 1490 | $\mathrm{A}_1'' \otimes \mathrm{A}_2'$<br>$\mathrm{E}_1' \otimes \mathrm{A}_2'$<br>$\mathrm{E}_1''/\mathrm{E}_2'' \otimes \mathrm{E}_2''$<br>$E_2''/E_1'' \otimes \mathrm{E}_2''$ | 6.5–6.9 μm + 13.5–13.7 μm modes | 1.000 |
| $C_{70}$ | 4.7–5.2 | 2334 | $\mathrm{A}_1'' \otimes \mathrm{A}_2'$<br>$\mathrm{E}_2' \otimes \mathrm{E}_2''$<br>$E_1' \otimes E_1''$ | 6.5–7.5 μm + 13.7–17.4 μm modes | 0.348 |

$C_{70}$ displays the same basic physical mechanism but with a much denser transition manifold. In the 3.3–5.2 μm region, $C_{70}$ contains 6821 non-zero combination bands and 77 non-zero overtone bands. However, the strongest transitions in each subregion are still combination bands, showing that overtone transitions are present but not dominant. This difference from $C_{60}$ reflects the lower symmetry of $C_{70}$, which relaxes selection rules and allows more anharmonic transitions to acquire finite intensity. The 3.3–3.9 μm region contains numerous relatively weak transitions, mainly involving combinations of 6.5–7.1 μm modes with 7.4–8.3 μm modes. In the 3.9–4.3 μm region, the dominant contributions arise from combinations of modes at 7.6–8.1 and 8.1–8.3 μm. The strongest calculated emission features occur in the 4.3–4.7 μm region, where modes at 6.5–6.9 μm combine with modes at 13.5–13.7 μm. The 4.7–5.2 μm region contains the largest number of non-zero transitions, primarily arising from combinations of 6.5–7.5 μm modes with 13.7–17.4 μm modes.

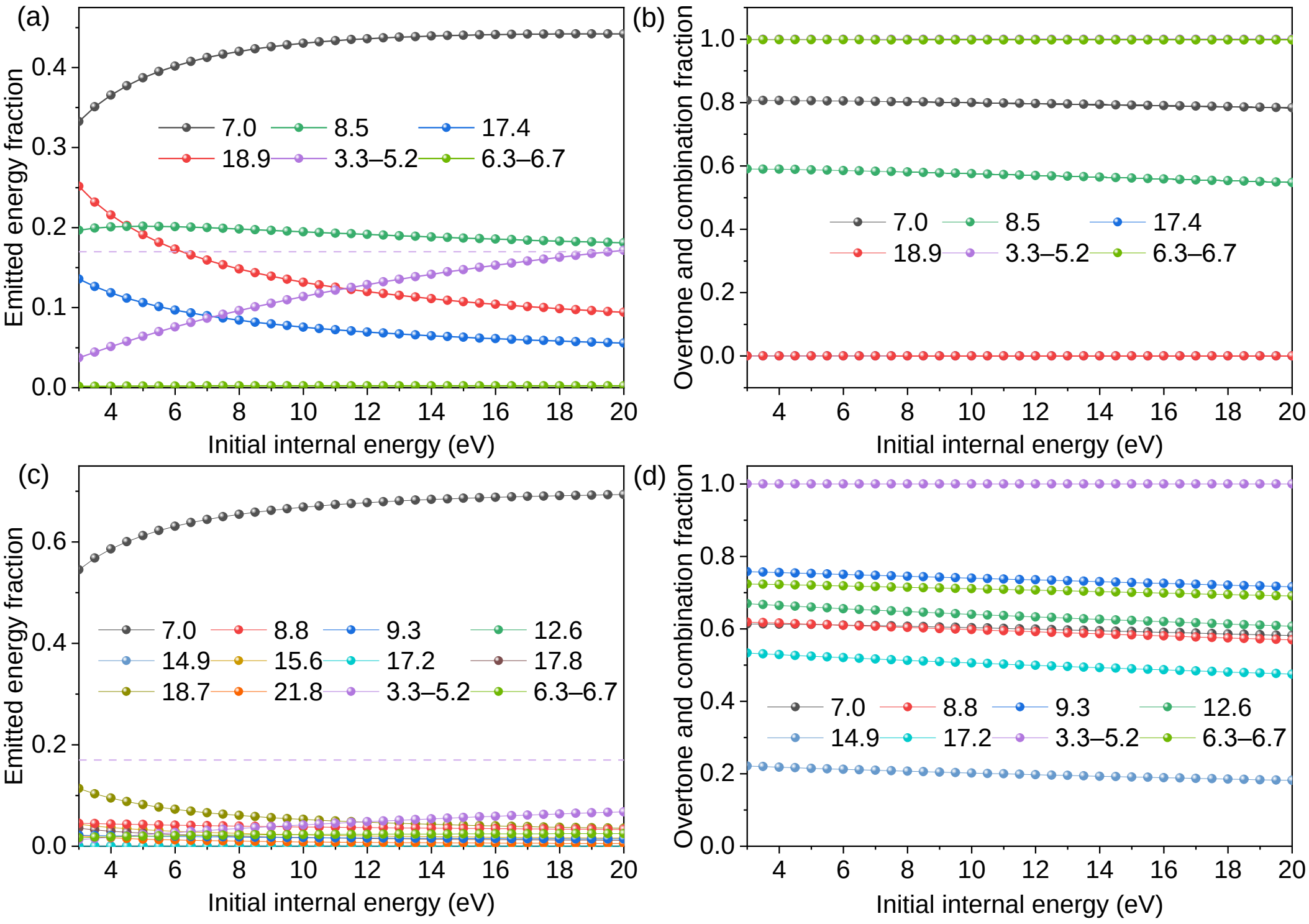

**Figure 2.** Initial-energy dependence of band-integrated cooling fractions and non-fundamental contributions for $C_{60}$ and $C_{70}$. Emitted energy fractions of selected $C_{60}$ (a) and $C_{70}$ (c) near- and mid-infrared bands as a function of the initial internal energy $E$. Fractional overtone-plus-combination contribution to the corresponding $C_{60}$ (b) and $C_{70}$ (d) band windows. The 17.4/18.9 μm and 3.3–5.2/6.3–6.7 μm curves overlap in panel (b). The 15.6, 17.8, 18.7, and 21.8 μm $C_{70}$ bands are not displayed in panel (d) because they are dominated by fundamental transitions.

Figure 2 connects the transition-level origin to the cooling energy budget. For $C_{60}$, the 3.3–5.2 μm emitted energy fraction increases with internal energy $E$, but it reaches the JWST-inferred level of approximately 17% only when $E$ approaches 20 eV. This energy is higher than the photon energies effectively available to neutral fullerenes in the adopted Tc 1 radiation field, where the stellar blackbody with $T = 34060$ K is concentrated at several to about 10 eV. Thus, although $C_{60}$ provides the main structural template for the JWST/NIRSpec near-infrared spectrum, pure $C_{60}$ cooling alone is unlikely to account for the full observed near-infrared energy fraction under the Tc 1 radiation field. Thus, a $C_{70}$ contribution may help account for the observed near-infrared energy fraction, although Figure 2 shows the dependence on initial internal energy rather than the full radiation-field-weighted emission under Tc 1 conditions. The actual energy distribution also depends on the stellar spectrum and wavelength-dependent absorption cross sections, while uncertainties in calculated transition intensities and possible contributions from other fullerene-related species preclude a definitive attribution.

Figure 2 also shows that anharmonic transitions modify the relative contributions of the $C_{60}$ mid-infrared fundamental bands. This result differs from previous UV-excited $C_{60}$ cooling models based mainly on the four fundamental bands, because those models did not explicitly include energy redistribution into nearby combination-band transitions (K. Sellgren et al. 2010). After non-fundamental transitions are included, the 7.0 μm window becomes the dominant $C_{60}$ cooling channel over a broad range of $E$. This enhancement is mainly caused by anharmonic transitions falling within or near the 7.0 μm band window, indicating that this window can receive a substantial contribution from combination-band emission (A. C. Brieva et al. 2016). Although the absolute intensities of calculated anharmonic transitions carry methodological uncertainty, this result indicates that the observational $C_{60}$ mid-infrared features, especially the 7.0 μm band, may contain both fundamental and combination-band emissions rather than being purely fundamental transitions.

The 6.3–6.7 μm spectral window was examined because a fullerene-related feature near 6.5 μm has been reported in Tc 1 and other fullerene-containing sources and has been discussed as $C_{60}$ combination bands in previous studies (G. Sloan et al. 2014; A. C. Brieva et al. 2016; M. M. Giese et al. 2026). Our results suggest that this window is not necessarily a pure $C_{60}$ diagnostic. For $C_{60}$, the 6.3–6.7 μm emission is almost entirely non-fundamental in origin but energetically weak. For $C_{70}$, combination transitions account for approximately 70% of the emission in the 6.3–6.7 μm window, corresponding to approximately 2.3% of its total calculated cooling at an initial internal energy of 10 eV. This result highlights the importance of non-fundamental transitions in this spectral region.

The 3.3–5.2 μm emission exhibits distinct spectral peaks arising from overlapping anharmonic transitions involving different combinations of normal vibrational modes. Individual combination and overtone transitions are much weaker than the mid-infrared fundamentals, but their large number allows them to carry a measurable fraction of the cooling energy. The increasing contribution of near-infrared emission with initial internal energy follows the well-established excitation dependence of higher-frequency vibrational transitions (A. G. G. M. Tielens 2021). Our calculations quantify this behavior for $C_{60}$ and $C_{70}$, showing how anharmonic combination bands contribute to the redistribution of cooling energy into the 3.3–5.2 μm region (Figure 2).

## 3.2. A unified near- and mid-infrared fullerene cooling signature in Tc 1

Figure 3 tests whether the same radiation-field-weighted $C_{60}$ and $C_{70}$ anharmonic cooling spectra can account for both the newly observed near-infrared features and the mid-infrared fundamental fullerene bands in Tc 1. In the 3.3–4.3 μm region, both $C_{60}$ and $C_{70}$ exhibit numerous relatively weak combination-band transitions compared with their stronger emission at 4.3–5.2 μm. These transitions produce distinguishable yet partially overlapping spectral features, several of which show reasonable positional correspondence with the observed JWST/NIRSpec emission (Figure 3a).

The 4.3–5.2 μm region provides a stronger diagnostic. The $C_{60}$ template gives pronounced features around 4.3–4.7 μm and additional peaks toward 4.8–5.2 μm, matching the main wavelength intervals where the observational Tc 1 spectrum shows its strongest near-infrared fullerene features. The $C_{70}$ template is broader and denser across the same region, consistent with its lower symmetry and larger number of allowed anharmonic transitions. Thus, both $C_{60}$ and $C_{70}$ exhibit distinct near-infrared combination-band features arising from cage-vibrational mode combinations, with their main peak positions showing reasonable overall correspondence with the observed Tc 1 spectrum.

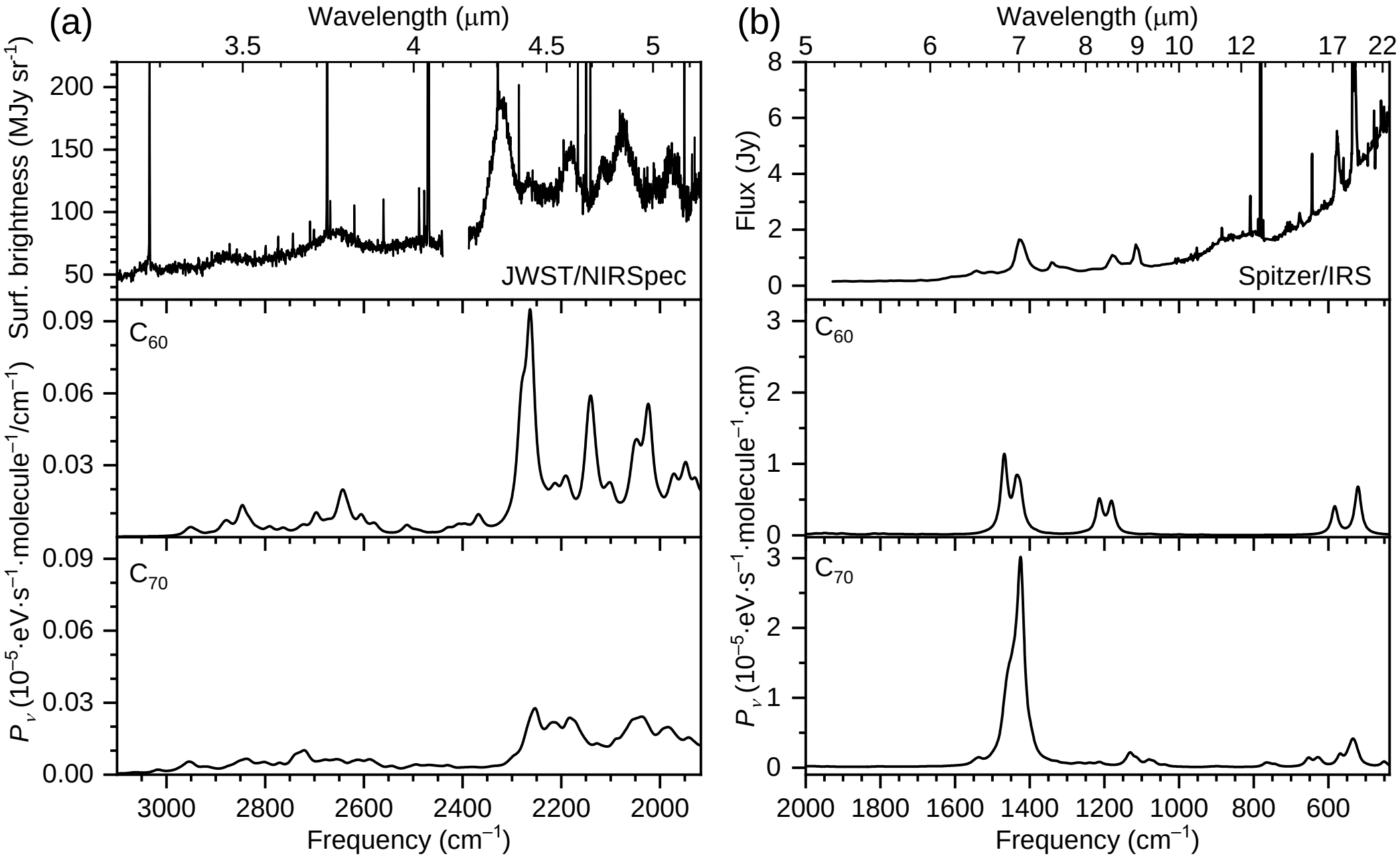

**Figure 3.** Comparison between the observational fullerene spectra of Tc 1 and the radiation-field-weighted anharmonic cooling spectra of $C_{60}$ and $C_{70}$ under the Tc 1 radiation field. (a) JWST/NIRSpec 3.3–5.2 μm spectrum of the fullerene ring (M. M. Giese et al. 2026) compared with the calculated near-infrared combination-band emission templates of $C_{60}$ and $C_{70}$. (b) Spitzer/IRS 5–22 μm spectrum (J. Cami et al. 2010) compared with the corresponding mid-infrared emission templates.

To assess whether including $C_{70}$ improves the fit beyond the $C_{60}$-only model, we compared three models over 3120–1900 cm$^{-1}$ (3.3–5.2 μm): a $C_{60}$-only model (1:0), an equal-integrated-emission 1:1 $C_{60}/C_{70}$ model, and a mixed model with freely varying template contributions. The $C_{60}$-only model yielded a root-mean-square error (RMSE) of 10.86 MJy sr$^{-1}$ and an uncertainty-weighted chi-squared statistic of 23994. The equal-integrated-emission model reduced these values to 9.83 MJy sr$^{-1}$ and 21695, respectively. Allowing the relative contributions to vary freely further reduced the chi-squared statistic to 21052, while maintaining an RMSE of 9.83 MJy sr$^{-1}$. Relative to the free-mixture model, the equal-integrated-emission and $C_{60}$-only models have ΔAIC/ΔBIC values of +641/+635 and +2940/+2934, respectively. These results indicate that including $C_{70}$ improves the fit relative to $C_{60}$ alone, while allowing unequal integrated-emission contributions further improves the uncertainty-weighted fit. A moving-block bootstrap test further supports the improvement of the free-mixture model over the $C_{60}$-only model ($p = 0.002–0.007$).

The free-mixture WLS fit assigns 37.7% of the total frequency-integrated fullerene emission over 3.3–5.2 μm to $C_{70}$ (Figure B1 in Appendix B), with a 95% bootstrap interval of 14.1–53.6%. This fraction represents the contribution of $C_{70}$ to the modeled integrated emission, rather than its molecular abundance. The reported interval quantifies the uncertainty conditional on the adopted templates, frequency calibration, and continuum treatment, and do not encompass all potential systematic errors.

The mid-infrared comparison in Figure 3(b) anchors this interpretation to the established Spitzer/IRS fullerene spectrum of Tc 1 (J. Cami et al. 2010). The calculated $C_{60}$ anharmonic cooling spectrum exhibits emission in the four characteristic mid-infrared regions near 7.0, 8.5, 17.4, and 18.9 μm, broadly consistent with the measured spectroscopic signatures of neutral $C_{60}$. However, discrepancies in relative intensities remain, reflecting uncertainties in the theoretical treatment of anharmonic transitions and their intensities. Quantitative validation will require more accurate gas-phase spectroscopic benchmarks.

Figure 3(b) also shows that anharmonicity can modify the apparent shape of the mid-infrared fullerene fundamental bands. Anharmonic calculations at both BP86 and B3LYP levels predict overlapping fundamental and combination-band contributions near 7.0 and 8.5 μm (Figure A1), although the predicted peak separations depend on the functional. At 8.5 μm, BP86 predicts a separation of 31 $cm^{-1}$, whereas the B3LYP peak positions differ by only 8 $cm^{-1}$. At 7.0 μm, the predicted separation is 43 $cm^{-1}$ with BP86 and exceeds 50 $cm^{-1}$ with B3LYP. Previous solid-state experiments revealed additional weak vibrational features near 7.0 μm, including possible combination-band contributions (Brieva et al. 2016). Similarly, the $C_{70}$ features around 8–9 μm are strongly affected by combination-band contributions. Weak, unidentified features in the astronomical spectrum may be related to these transitions, although their assignments remain uncertain. Given the methodological uncertainties in calculated frequencies and intensities, gas-phase spectroscopic measurements are essential for validating these predictions. These results also highlight the importance of accounting for non-fundamental transitions when interpreting astronomical fullerene emissions.

Additional simulations using NLTE stellar-atmosphere models and varying internal extinction show that the radiation-field assumptions affect the mean absorbed photon energies. Compared with a 30000 K blackbody, the TMAP model increases these energies from 8.23 to 9.12 eV for $C_{60}$ and from 7.53 to 8.70 eV for $C_{70}$. With $A_V = 0.2$ mag, these corresponding values decrease to 8.64 and 7.95 eV, respectively. Nevertheless, the calculated 3.3–5.2 μm cooling fractions vary only modestly, from 9.97% to 10.62% for $C_{60}$ and from 3.93% to 4.26% for $C_{70}$. The solar-metallicity OSTAR2002 model yields mean absorbed photon energies of 8.88 eV for $C_{60}$ and 8.39 eV for $C_{70}$, compared with 9.12 and 8.70 eV, respectively, for the pure-hydrogen TMAP model. The corresponding 3.3–5.2 μm cooling fractions are 10.46% and 4.18%, compared with 10.62% and 4.26% for TMAP. Furthermore, the normalized emission profiles from the two atmosphere models are nearly identical in this wavelength range, with Pearson correlation coefficients close to 1 for both $C_{60}$ and $C_{70}$. These comparisons demonstrate that although the stellar-atmosphere composition affects the absorbed photon-energy distribution and absolute emission intensities, the predicted near-infrared combination-band profiles remain highly robust against the choice of NLTE stellar-atmosphere models.

## 3.3. Near-infrared fullerene combination bands beyond Tc 1: candidate signatures and JWST test

The Tc 1 results motivate searches for near-infrared fullerene combination bands in other fullerene-containing environments. The most direct candidates are planetary nebulae with established or proposed mid-infrared $C_{60}$ emission. M 4-18 is particularly relevant because it has been reported to show neutral $C_{60}$ infrared bands and also has AKARI/IRC 2.5–5.0 μm coverage (R. Ohsawa et al. 2016; C.-H. Hsia et al. 2026). As shown in Figure 4(a), its near-infrared spectrum contains strong H I and $H_2$ lines together with 3.3 and 3.4 μm unidentified infrared emissions, indicating substantial contamination from gas and hydrocarbon features. To examine the possible fullerene contributions, we masked the prominent $H_2$ emission lines and decomposed the residual structures in the 4.20–4.95 μm region using Gaussian/Lorentzian profiles (Figure 4(b–d)). Several fitted peaks show approximate positional correspondence with features in the JWST/NIRSpec spectrum of Tc 1: the peaks at 4.29 and 4.38 μm in M 4-18 are close to those at 4.30 and 4.41 μm in Tc 1; the features at 4.55 and 4.58 μm lie near the Tc 1 feature at 4.58 μm; and the peaks at 4.78 and 4.85 μm show correspondence with those at 4.72 and 4.81 μm, respectively. These similarities suggest that, despite the contamination from PAH and atomic/molecular emission, some residual emission structures remain consistent with the near-infrared fullerene features identified in Tc 1. Nevertheless, given the limited spectral resolution and sensitivity of AKARI, these correspondences remain tentative and cannot establish the molecular origins of the individual bands. Higher-resolution JWST/NIRSpec observations are needed to compare the observed features directly with the predicted $C_{60}$ and $C_{70}$ combination-band patterns.

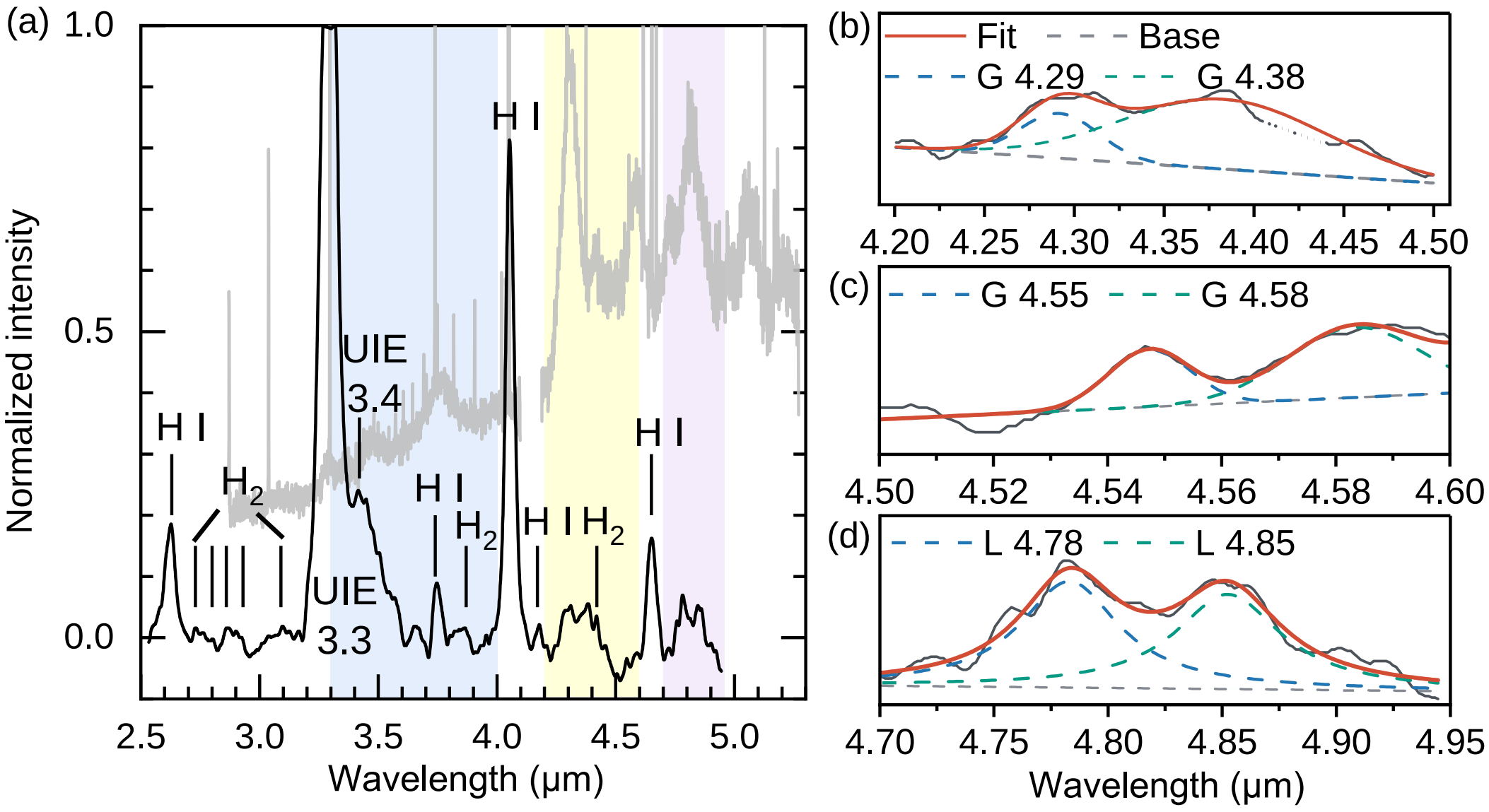

**Figure 4.** (a) Comparison of the AKARI/IRC spectrum of M 4-18 (black curve; R. Ohsawa et al. 2016; C.-H. Hsia et al. 2026) with the JWST/NIRSpec spectrum of the fullerene ring in Tc 1 (gray curve; M. M. Giese et al. 2026). The spectra are normalized and scaled solely to facilitate comparison of their spectral profiles. The blue, yellow, and purple shaded regions mark wavelength intervals where unresolved $C_{60}$/$C_{70}$ combination-band emission may contribute after excluding prominent PAH, H I, and $H_2$ features. (b)–(d) Gaussian (G) and Lorentzian (L) decomposition of the residual emission in the 4.20–4.50, 4.50–4.70, and 4.70–4.95 μm regions, respectively, after masking the prominent $H_2$ emission lines. The individual fitted components and their combined profiles are shown together with the observed spectra.

Other $C_{60}$-containing Galactic planetary nebulae compiled by Otsuka et al., including Hen 2-68, IC 2501, K 3-62, M 1-6, M 1-9, and SaSt 2-3 (M. Otsuka et al. 2014), provide additional potential targets. The AKARI/IRC atlas of Galactic planetary nebulae offers a broader sample for identifying residual emissions after masking H I, $H_2$, He, and high-ionization fine-structure lines (R. Ohsawa et al. 2016). Reflection nebulae and photodissociation regions, such as NGC 7023 and NGC 2023, also provide potential environments for testing the predicted fullerene features, although their strong 3.3 and 3.4 μm carbonaceous emissions must be carefully distinguished from fullerene contributions (K. Sellgren et al. 1985; K. Sellgren et al. 2010; D. Van De Putte et al. 2026).

Future JWST/NIRSpec observations of known $C_{60}$/$C_{70}$-containing sources may therefore focus on testing the specific species-resolved spectral patterns predicted in this work across the 3.3–5.2 μm range, particularly the 4.3–4.7 and 4.8–5.2 μm regions. A convincing identification would require multiple observational features to show consistent wavelength and profile correspondence with the calculated $C_{60}$ and/or $C_{70}$ templates after accounting for atomic, molecular, and PAH contributions. Such observations would provide a useful test of the predicted fullerene combination-band patterns and their applicability to astrophysical environments beyond Tc 1.

## Conclusions

We have developed species-resolved anharmonic cooling models for neutral $C_{60}$ and $C_{70}$, explicitly incorporating non-fundamental vibrational transitions into their infrared cooling cascades. Our calculations provide the first detailed theoretical predictions of $C_{70}$ combination-band emission in the 3.3–5.2 μm region and reveal distinct spectral features arising from cage-vibrational mode combinations in both species. Several predicted near-infrared features show qualitative correspondence with the JWST/NIRSpec spectrum of Tc 1, and the WLS fit using frequency-integrated-emission-normalized templates assigns 37.7% of the total modeled frequency-integrated fullerene emission over 3.3–5.2 μm to $C_{70}$, with a 95% bootstrap interval of 14.1–53.6%.

This model-dependent emission fraction quantifies the relative contribution of $C_{70}$ to the modeled emission and should not be interpreted as its molecular abundance.

The cooling calculations further reveal the excitation-energy dependence of near-infrared emission and predict additional non-fundamental contributions near the 7.0 and 8.5 μm bands, suggesting that these features may not arise exclusively from fundamental vibrational transitions. These predictions extend previous experimental evidence for weak vibrational features near 7.0 μm, although their detailed spectral structures require further validation. The archival AKARI/IRC spectrum of M 4-18 exhibits weak, unassigned features in the 3.3–5.0 μm region that warrant future investigation. These results provide theoretical references and testable predictions for future JWST observations beyond Tc 1, and highlight the need for gas-phase spectroscopic benchmarks to establish reliable band assignments and intensities.

## Acknowledgments

This work used JWST/NIRSpec observations obtained from the Mikulski Archive for Space Telescopes (MAST; DOI: 10.17909/5qz6-ay45). This work was also based in part on observations made with the Spitzer Space Telescope (AORKEY 11321600), which was operated by the Jet Propulsion Laboratory, California Institute of Technology, under a contract with NASA, with the corresponding data retrieved from the Spitzer Heritage Archive (SHA; DOI: 10.26131/IRSA543). The work was supported by the National Natural Science Foundation of China (223B2306), the Natural Science Basic Research Program of Shaanxi Province (2025JC-JCQN-043), the Postdoctoral Fellowship Program of CPSF (GZC20250726), and the Fundamental Research Funds for the Central Universities, China.

## Appendix A. Benchmarking of anharmonic vibrational calculations

Table A1 compares the calculated and experimental $C_{60}$ fundamental frequencies. Although B3LYP yields a lower uncalibrated mean absolute error (7.79 $cm^{-1}$) than BP86 (14.90 $cm^{-1}$), BP86 exhibits a consistent negative bias, yielding a lower in-sample root-mean-square error after linear calibration (4.58 vs. 8.52 $cm^{-1}$). Figure A1 further illustrates functional-dependent differences in anharmonic spectral features, particularly for $C_{70}$, highlighting uncertainties in combination-band frequencies and intensities. Figure A2 provides a direct comparison between the $C_{60}$ combination-band spectrum calculated in this work at the BP86/6-31G(d) level and that reported by Giese et al. (2026) at the B3LYP/6-31G level. The two spectra exhibit broadly similar band profiles, although modest differences remain in individual peak positions and relative intensities. Unlike Giese et al. (2026), who empirically aligned their anharmonic spectrum with the observed near-infrared features, our primary frequency calibration was derived from the observed $C_{60}$ fundamental bands; with the additional two-interval alignment to the Tc 1 spectrum, our calculated templates show overall agreement with the observational peak positions and spectral profile across 3.3–5.2 μm (Figure B1).

**Table A1.** Comparison of experimental and calculated original anharmonic band centers for the four infrared-active fundamental modes of neutral $C_{60}$ at the BP86/6-31G(d) and B3LYP/6-31G(d) levels. All values are in $cm^{-1}$.

| Band | Exptl. Freq. | BP86/6-31G(d) | Deviation | B3LYP/6-31G(d) | Deviation |
| --- | --- | --- | --- | --- | --- |
| $F_{1u}(1)$ | 527 | 508.66 | –18.34 | 529.68 | +2.68 |
| $F_{1u}(2)$ | 576 | 570.12 | –5.88 | 570.15 | –5.85 |
| $F_{1u}(3)$ | 1182 | 1165.77 | –16.23 | 1193.27 | +11.27 |
| $F_{1u}(4)$ | 1429 | 1409.85 | –19.15 | 1417.65 | –11.35 |
| MAE | / | / | 14.90 | / | 7.79 |
| RMSE | / | / | 15.82 | | 8.62 |
| Mean signed error | / | / | –14.90 | / | –0.81 |

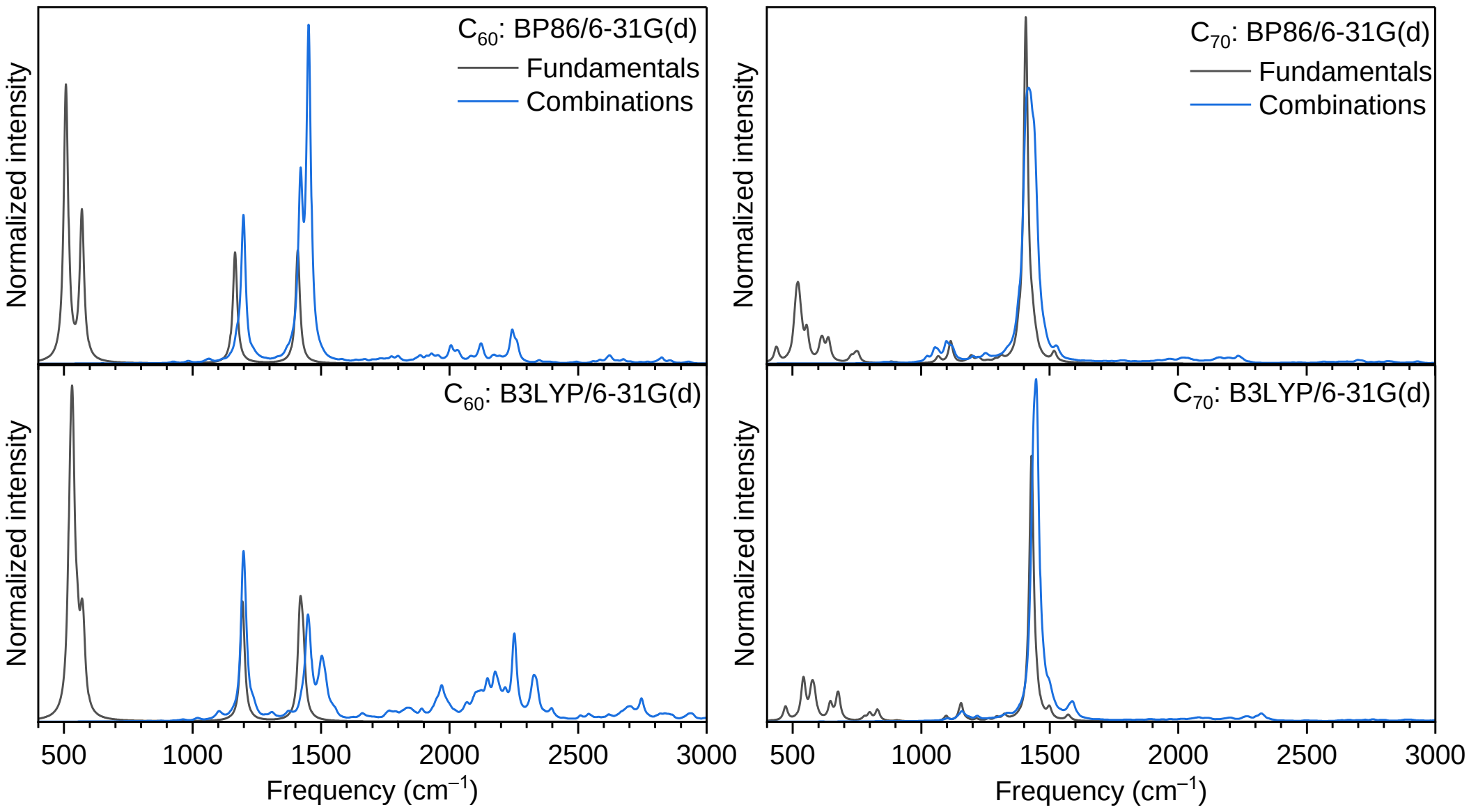

**Figure A1.** Comparison of the calculated vibrational spectra of $C_{60}$ and $C_{70}$ at the BP86/6-31G(d) and B3LYP/6-31G(d) levels. Black curves represent fundamental transitions positioned at VPT2 anharmonic frequencies and weighted by harmonic infrared intensities, whereas blue curves represent combination-band transitions weighted by their anharmonic intensities. All transitions were broadened using Lorentzian profiles with a full width at half maximum (FWHM) of 20 $cm^{-1}$. The spectra are presented against wavenumber without empirical frequency calibration.

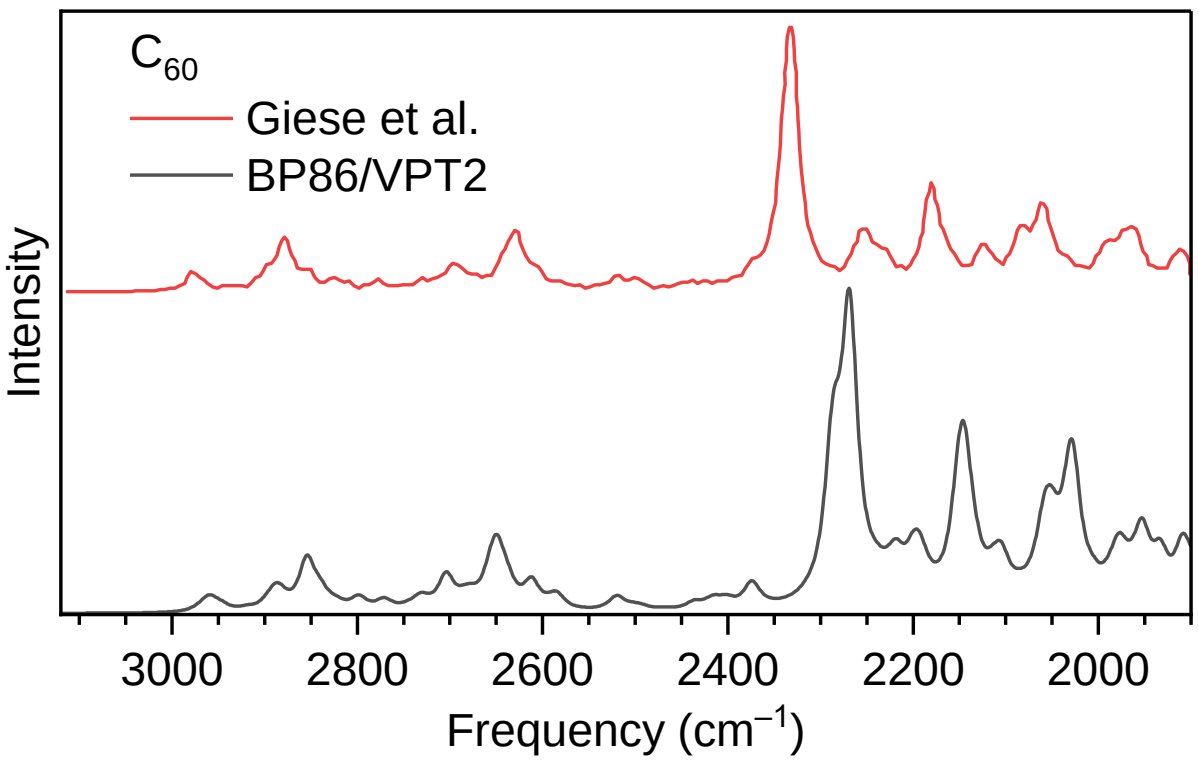

**Figure A2.** Comparison of the $C_{60}$ anharmonic combination-band spectra calculated in this work at the BP86/6-31G(d) level (red) and by Giese et al. (2026) at the B3LYP/6-31G level (black). Despite differences in individual peak positions and relative intensities, the two calculations show broadly similar distributions of prominent combination-band features.

## Appendix B. Quantitative Fitting of the Tc 1 Near-Infrared Spectrum

To evaluate the contribution of $C_{70}$, we compared $C_{60}$-only, constrained 1:1 $C_{60}/C_{70}$, and free-ratio mixed models over 3120–1900 $cm^{-1}$ (3.3–5.2 μm). The $C_{60}$ and $C_{70}$ templates are normalized to unit frequency-integrated emission over 3.3–5.2 μm before fitting. The free-ratio model yields an RMSE of 9.83 MJy $sr^{-1}$, essentially identical to that of the 1:1 model (9.83 MJy $sr^{-1}$) and lower than that of the $C_{60}$-only model (10.86 MJy $sr^{-1}$). However, it yields a lower uncertainty-weighted chi-squared statistic (21052) than the $C_{60}$-only (23994) and 1:1 (21695) models, and is also favored by AIC and BIC. The fitted $C_{70}$ contribution is approximately 37.7% of the total frequency-integrated fullerene emission (95% bootstrap interval: 14.1–53.6%). This fraction represents the relative contribution to the modeled integrated emission rather than the molecular abundance ratio.

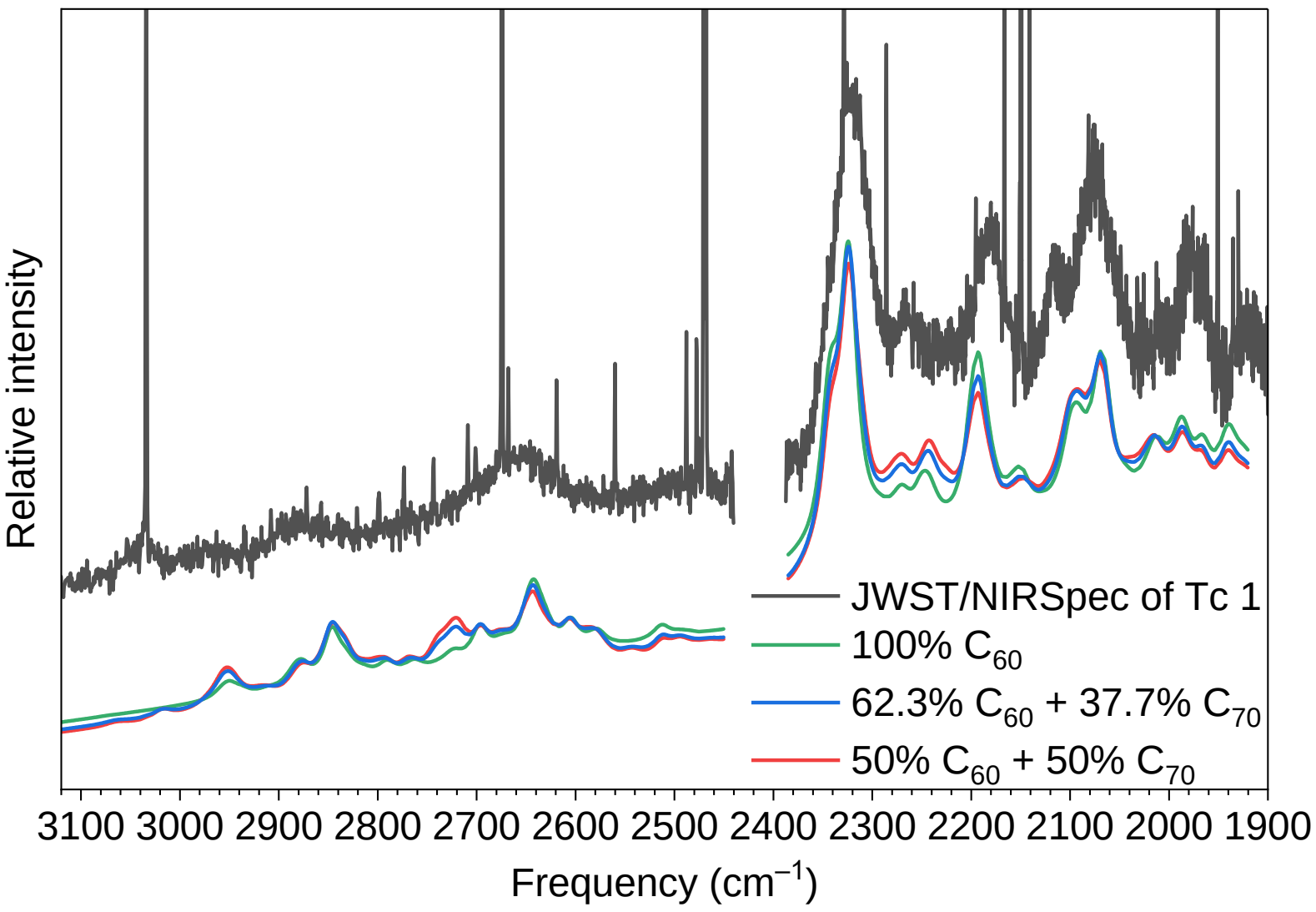

**Figure B1.** Comparison of the observed Tc 1 spectrum with three $C_{60}/C_{70}$ models over 3120–1900 $cm^{-1}$ (3.3–5.2 μm): the $C_{60}$-only model, the equal-integrated-emission (1:1) $C_{60}/C_{70}$ model, and the best-fit free-ratio $C_{60}/C_{70}$ model obtained using weighted least-squares (WLS) fitting. Given the overall agreement between the theoretical relative peak-intensity patterns and the observed spectral features, the two-interval peak-position alignment described in Section 2 is applied, using shifts of +51.9 to +83.9 $cm^{-1}$ over 1920–2385 $cm^{-1}$ and +19.1 to +21.5 $cm^{-1}$ over 2450–3120 $cm^{-1}$, respectively. The $C_{60}$ and $C_{70}$ cooling templates are normalized to unit frequency-integrated emission over 3.3–5.2 μm before fitting their relative contributions. The best-fit model assigns 37.7% of the total frequency-integrated emission to $C_{70}$.

## References

Barone, V. 2005, JChPh, 122, 014108

Barone, V., Biczysko, M., & Bloino, J. 2014, PCCP, 16, 1759

Becke, A. D. 1988, PhRvA, 38, 3098

Berkowitz, J. 1999, JChPh, 111, 1446

Bernard-Salas, J., Cami, J., Peeters, E., et al. 2012, ApJ, 757, 41

Berné, O., Cox, N., Mulas, G., & Joblin, C. 2017, A&A, 605, L1

Brieva, A. C., Gredel, R., Jäger, C., et al. 2016, ApJ, 826, 122

Cami, J., Bernard-Salas, J., Peeters, E., & Malek, S. E. 2010, Sci, 329, 1180

Cami, J., Peeters, E., Bernard-Salas, J., et al. 2018, Galaxies, 6, 101

Campbell, E. K., Holz, M., Gerlich, D., & Maier, J. P. 2015, Natur, 523, 322

Cardelli, J. A., Clayton, G. C., & Mathis, J. S. 1989, ApJ, 345, 245

Castellanos, P., Berné, O., Sheffer, Y., et al. 2014, ApJ, 794, 83

Chornay, N., & Walton, N. 2021, A&A, 656, A110

Cordiner, M., Linnartz, H., Cox, N., et al. 2019, ApJL, 875, L28

Draine, B., & Li, A. 2001, ApJ, 551, 807

Frisch, M. J., Trucks, G. W., Schlegel, H. B., et al. 2013, Gaussian 09, Rev. E.01

García-Hernández, D. A., Iglesias-Groth, S., Acosta-Pulido, J., et al. 2011a, ApJL, 737, L30

García-Hernández, D. A., Manchado, A., García-Lario, P., et al. 2010, ApJL, 724, L39

García-Hernández, D. A., Rao, N. K., & Lambert, D. L. 2011b, ApJ, 729, 126

García-Hernández, D. A., Villaver, E., García-Lario, P., et al. 2012, ApJ, 760, 107

Gielen, C., Cami, J., Bouwman, J., et al. 2011, A&A, 536, A54

Giese, M. M., Esposito, V. J., Van Schuylenbergh, S., et al. 2026, ApJL, 1004, L32

Gómez-Muñoz, M., García-Hernández, D., Manchado, A., et al. 2024, MNRAS, 528, 2871

Hariharan, P. C., & Pople, J. A. 1973, AcTC, 28, 213

Hehre, W. J., Ditchfield, R., & Pople, J. A. 1972, JChPh, 56, 2257

Hsia, C.-H., Sadjadi, S., Parker, Q. A., et al. 2026, FNCN, 34, 1179

Katz, E., Salzmann, H., Weber, J. M., & McCoy, A. B. 2026, JPCA, 130, 6659

Lanz, T., & Hubeny, I. 2003, APJS, 146, 417

Mackie, C. J., Chen, T., Candian, A., et al. 2018, JChPh, 149, 134302

McCoy, A. B. 2026, JPCA, 130, 6669

McGuire, B. A. 2022, ApJS, 259, 30

Mulas, G., Falvo, C., Cassam-Chenaï, P., & Joblin, C. 2018, JChPh, 149, 144102

Ohsawa, R., Onaka, T., Sakon, I., et al. 2016, AJ, 151, 93

Otsuka, M., Kemper, F., Cami, J., et al. 2014, MNRAS, 437, 2577

Pathak, A., & Rastogi, S. 2008, A&A, 485, 735

Peeters, E., Tielens, A. G., Allamandola, L. J., & Wolfire, M. G. 2012, ApJ, 747, 44

Perdew, J. P., & Wang, Y. 1992, PhRvB, 45, 13244

Puletti, F., Malloci, G., Mulas, G., & Cecchi-Pestellini, C. 2010, MNRAS, 402, 1667

Rauch, T., Demleitner, M., Hoyer, D., & Werner, K. 2018, MNRAS, 475, 3896

Salzmann, H., McCoy, A. B., & Weber, J. M. 2024, JPCA, 128, 4225

Sellgren, K., Allamandola, L., Bregman, J., et al. 1985, ApJ, 299, 416

Sellgren, K., Werner, M. W., Ingalls, J. G., et al. 2010, ApJL, 722, L54

Sloan, G., Lagadec, E., Zijlstra, A., et al. 2014, ApJ, 791, 28

Tielens, A. G. G. M. 2021, Molecular astrophysics (Cambridge University Press)

Van De Putte, D., Gordon, K., Misselt, K., et al. 2026, A&A, 710, A60

Xu, J. Z., & Hou, G.-L. 2022, PhRvA, 106, 056801

Xu, J. Z., Li, A. G., Li, X. H., & Hou, G.-L. 2023, MNRAS, 525, 3061

Xu, J. Z., Xin, J. Q., & Hou, G.-L. 2026, Near-Infrared Combination Bands of Cosmic Fullerenes: $C_{60}/C_{70}$ Contributions in Tc 1 and Implications for Other Sources, Zenodo, doi: 10.5281/zenodo.25402434

Yagi, H., Nakajima, K., Koswattage, K., et al. 2009, JChPh, 130, 234510

Zhang, Y., & Kwok, S. 2011, ApJ, 730, 126